\documentclass[aps,prl,reprint,superscriptaddress,amsmath,amssymb,floatfix]{revtex4-2}

\usepackage{bm}
\usepackage{graphicx}
\usepackage{hyperref}

\newcommand{\kk}{\bm{k}}
\newcommand{\dd}{\bm{d}}
\newcommand{\nn}{\hat{\bm{n}}}
\newcommand{\ee}{\mathrm{e}}
\newcommand{\ii}{\mathrm{i}}
\newcommand{\ddk}{\mathrm{d}^2k}
\newcommand{\Om}{\Omega}
\newcommand{\Th}{\Theta}
\newcommand{\Ph}{\Phi}
\newcommand{\vJ}{\bm{J}}
\newcommand{\BZ}{\mathrm{BZ}}
\newcommand{\dg}{\dagger}
\newcommand{\ket}[1]{\left|#1\right\rangle}
\newcommand{\bra}[1]{\left\langle#1\right|}
\newcommand{\hyp}{\mathrm{hyp}}

\newcommand{\prsec}[1]{\par\vspace{0.55em}\noindent\emph{#1.}\hspace{0.45em}\ignorespaces}

\newcommand{\smsec}[1]{\par\vspace{0.9em}\noindent{\bfseries #1}\par\nobreak\vspace{0.35em}\noindent\ignorespaces}

\begin{document}

\title{Quantum hyperspin Hall insulator}

\author{Yang Liu}
\author{Cong Yang}
\author{Shihao Zhang}
\thanks{Corresponding author: zhangshh@hnu.edu.cn}
\affiliation{School of Physics and Electronics, Hunan University, Changsha 410082, China}

\date{\today}

\begin{abstract}
Altermagnets are compensated magnets whose bands are spin split although the
net magnetization vanishes.  The topological phases proposed for them rely on a
conserved spin component that spin-orbit coupling destroys.  In a hyperspin
altermagnet the conserved quantity is instead a hyperspin, the direct sum of
the spin operators of the two magnetic subsystems.  It labels the bands much as
a spin does, while the physical spin precesses and is not quantized.  We show
that the four-band Hamiltonian splits, for arbitrary hoppings, into two
two-level blocks labelled by the hyperspin projection.  The Berry curvature of
each block follows in closed form from a single unit vector, and an antiunitary
operation squaring to minus one forces the two blocks to carry opposite Chern
numbers while protecting a $\mathbb{Z}_2$ invariant.  The charge Hall
conductance, being the sum of the two Chern numbers, vanishes identically.  The
difference, the hyperspin Chern number, quantizes a magnetic moment current
and, at a termination that preserves the symmetry, produces a helical edge
with conductance $2e^{2}/h$.  For a minimal square-lattice model the phase
boundary is obtained in closed form.  The mechanism requires only a coplanar
noncollinear magnet with a conserved hyperspin, which makes the topological
phase accessible in a broad class of compensated magnets.
\end{abstract}

\maketitle

\textit{Introduction}.  Altermagnets are collinear magnets in which the two spin sublattices are connected by a crystalline rotation rather than by a translation or an inversion centre~\cite{Smejkal2020,Hayami2019,PhysRevB.75.115103,Yuan2020,Smejkal2022,Smejkal2022b,Smejkal2022c,Gonzalez2021,Naka2019,chen2023spin,aV2Se2O,guo2024valley,zhang2025sliding,fu2026perfect,fukaya2025superconducting,rkkyam,spammohsen,zhang2026topological,metricoptsel,gao2023ai,qu2024extremely,ce4sb3,xu2025chemical,zhang2026third,Zhang2026hm}.  Their bands are spin split although the net magnetization vanishes, the splitting alternates in sign in momentum space and survives without spin-orbit coupling~\cite{Fedchenko2024}, and it has been resolved in MnTe and CrSb~\cite{Krempasky2024,Reimers2024}.  The splitting is useful for topology because the spin remains a good quantum number: $S_{\parallel}$, the component along the ordered moment, commutes with the Hamiltonian, and $\langle S_{\parallel}\rangle=\pm\hbar/2$ is quantized, so that the two spin channels can be addressed separately~\cite{Bai2022,Bose2022}.  The topological phases proposed for this class rest on the same premise~\cite{Chen2026}.  Spin-orbit coupling, present to some degree in every crystal, makes the spin nonconserved~\cite{Sinova2015} and removes the plateau.

The topological argument requires a conserved quantity, not necessarily the physical spin.  Reference~\cite{Ma2026} showed that a magnet that is coplanar but noncollinear in real space as shown in Fig.~1(a)~\cite{Kubler2014,Chen2014,Nakatsuji2015,Nayak2016,Wang2026CeNiAsO} has no spin quantum number: $[\mathcal{H},\bm S]\neq0$, and $\langle\bm S\rangle$ precesses with $\kk$ and never reaches $\pm\hbar/2$.  Such a compensated magnet, in which the conserved quantity is the hyperspin rather than the physical spin, is a hyperspin altermagnet.  Its hyperspin $\vJ_y$, the direct sum of the spin operators of its two magnetic subsystems, commutes with $\mathcal{H}$, keeps the bands collinear in $\kk$ and gives them an odd-wave splitting; the current it carries is spin-neutral~\cite{Shao2021}.  What that proposal left open is the topology.  The spectrum, the Berry curvature, the Chern numbers and the phase boundaries of the four-band model had not been worked out, and neither had the symmetry that protects a response beyond a bare $\mathrm U(1)$.

Here we show that the Hamiltonian splits, for arbitrary hoppings, into two decoupled two-level systems, or blocks, labelled by the hyperspin projection $s=\pm1$.  This reduction makes the Berry curvature of each block a closed-form function of one unit vector.  An antiunitary operation $\Th\tau$, combining complex conjugation, a $\pi$ rotation of the hyperspin and the half translation of each collinear subsystem, squares to $-1$, exchanges the two blocks and forces their Chern numbers to be opposite.  The charge Hall conductance is the sum of the two Chern numbers and therefore vanishes, while the difference, the hyperspin Chern number, quantizes a magnetic moment current.  We derive the quantized response, identify its edge and field-gradient signatures, and obtain the phase boundary of the minimal square-lattice model in closed form.

\begin{figure}[t]
\includegraphics[width=0.45\textwidth]{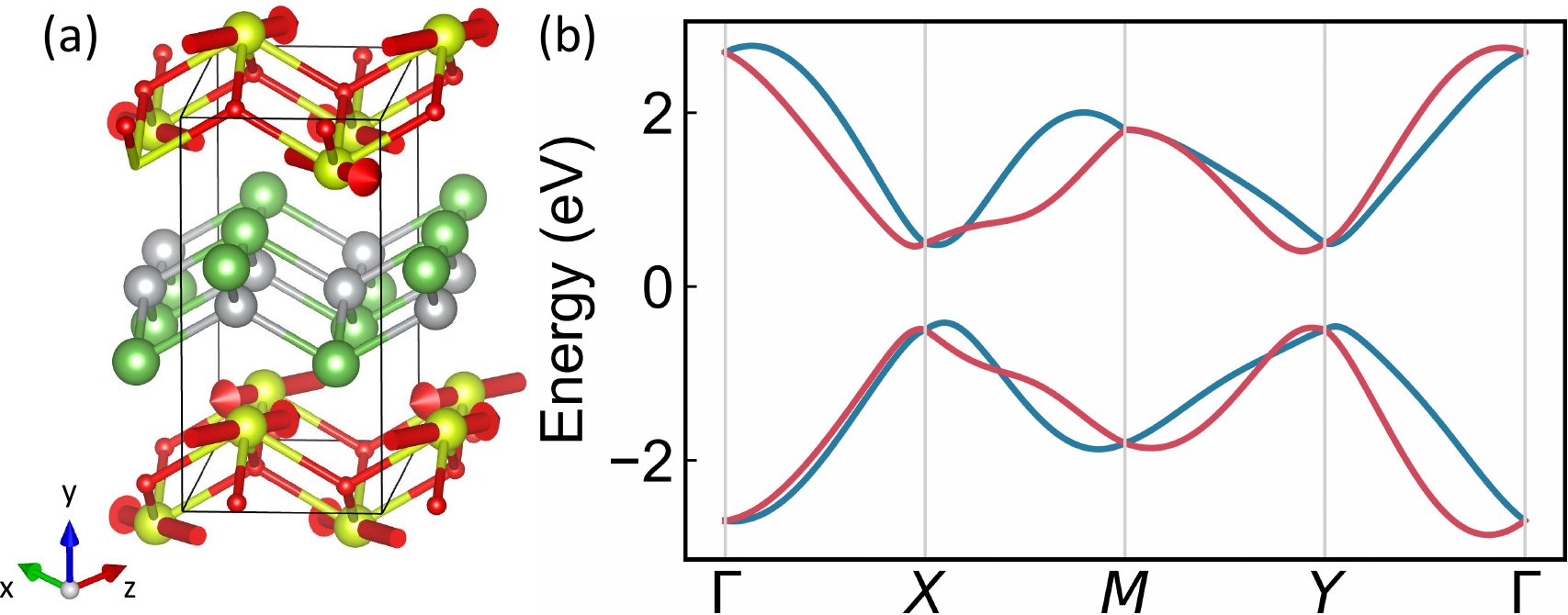}
\caption{Model and hyperspin-resolved band structure.  (a) Crystal structure of the $p$-wave magnet CeNiAsO~\cite{Wang2026CeNiAsO}; the magnetic Ce atoms form the two sublattices $A$ and $B$.  (b) Energy bands coloured by $j_y$. The blue lines refer to $+\hbar/2$ block, and red lines represent $-\hbar/2$ block. They are twofold degenerate at $\Gamma$, $X$, $M$, $Y$ and split inside the zone.} 
\label{fig:model}
\end{figure}

\prsec{Model and exact block decomposition}  We consider a compensated magnet with two magnetic subsystems $A$ and $B$.  Each subsystem has a collinear exchange field, and the two local moments $\bm M_A$ and $\bm M_B$ are coplanar, tilted by an angle $\theta$.  In the basis $(\ket{u^{\uparrow}_{A}},\ket{u^{\downarrow}_{A}},\ket{u^{\uparrow}_{B}},\ket{u^{\downarrow}_{B}})$, where $\uparrow,\downarrow$ are quantized along the local moments, the Hamiltonian reads
\begin{equation}
\begin{aligned}
\mathcal{H}(\kk)=h_0\,\mathbb{I}_4
&+\tau_z\otimes(h_1\mathbb{I}_2+h_Q\sigma_y)\\
&+\mathbb{I}_2\otimes h_D\sigma_y
+\tau_+\otimes(h_2\mathbb{I}_2+h_3\sigma_y)\\
&+\tau_-\otimes(h_2^{*}\mathbb{I}_2+h_3^{*}\sigma_y),
\end{aligned}
\label{eq:H}
\end{equation}
with $h_{0,1}$ real, $h_{2,3}$ complex, and $h_D,h_Q$ real.  Here $\tau_\pm=\tfrac12(\tau_x\pm\ii\tau_y)$, the $\sigma$'s act on the local spin, and the $\tau$'s act on the subsystem index.  The form of Eq.~(\ref{eq:H}) follows from the order.  The conserved operator is the hyperspin $\vJ_y=(\hbar/2)\mathbb{I}_2\otimes\sigma_y$, the direct sum of the two subsystem spins projected on the bisector of the moments.  Since $\vJ_y$ acts as the identity on the sublattice index, the condition $\bigl[\mathcal{H},\vJ_y\bigr]=0$ restricts the spin content of every term to the span of $\mathbb{I}_2$ and $\sigma_y$.  Hermiticity then leaves the eight real functions of $\kk$ displayed in Eq.~(\ref{eq:H}), namely $h_0,h_1,h_D,h_Q$ and the real and imaginary parts of $h_2,h_3$, and
\begin{equation}
\bigl[\mathcal{H}(\kk),\vJ_y\bigr]=0
\label{eq:commute}
\end{equation}
holds for arbitrary coefficient functions.  The physical spin is a different operator.  The two local quantizations are tilted by $\theta$ and the basis is not orthogonal, $\gamma(\kk)=\langle u_{A}|u_{B}\rangle\neq0$, so the matrix of $\bm S$ carries inter-subsystem blocks, $[\mathcal{H},\bm S]\neq0$, and $\langle\bm S\rangle$ depends on $\kk$.

Because $\vJ_y$ is diagonal in the $\sigma_y$ eigenbasis, diagonalizing $\sigma_y$ block-diagonalizes the Hamiltonian exactly:
\begin{equation}
\begin{gathered}
U^{\dg}\mathcal{H}(\kk)\,U=
\begin{pmatrix} M_{+} & 0\\ 0 & M_{-}\end{pmatrix},\\
M_{s}=(h_0+s\,h_D)\,\mathbb{I}_2+\dd^{(s)}\!\cdot\!\bm{\sigma},
\end{gathered}
\label{eq:blocks}
\end{equation}
where $s=\pm1$ is the eigenvalue of $\vJ_y$ in units of $\hbar/2$ and
\begin{equation}
\begin{aligned}
\dd^{(s)}(\kk)=\bigl(&\mathrm{Re}\,h_2+s\,\mathrm{Re}\,h_3,\;
-\mathrm{Im}\,h_2-s\,\mathrm{Im}\,h_3,\\
&\;h_1+s\,h_Q\bigr).
\end{aligned}
\label{eq:dvec}
\end{equation}
The spectra are $\varepsilon_{s,\pm}=h_0+s\,h_D\pm|\dd^{(s)}|$, and every eigenstate is an eigenstate of $\vJ_y$ with $j_y=s\hbar/2$.  The four-band problem is thus two independent two-level systems.  The parameters have a direct reading: $h_D$ shifts the two blocks in opposite directions, $h_Q$ reverses the $z$ component of the effective field $\dd^{(s)}$ between them, and $h_0$ is a common energy shift that drops out of the response.

The noncollinear order also supplies an effective time reversal.  Neither time reversal nor the half translation alone is a symmetry, because the order is coplanar but not collinear. The antiunitary operation
\begin{equation}
\begin{gathered}
\Th\tau=\hat K\,e^{\ii\pi\vJ_y/\hbar}\,\tau,\qquad
U_{\Th}\mathcal{H}^{*}(\kk)U_{\Th}^{\dg}=\mathcal{H}(-\kk),\\
U_{\Th}=\mathbb{I}_2\otimes(-\ii\sigma_y),\qquad
U_{\Th}U_{\Th}^{*}=-\mathbb{I},
\end{gathered}
\label{eq:tautau}
\end{equation}
combines complex conjugation, a $\pi$ rotation about the hyperspin axis and the half translation $\tau$ that relates the two magnetic atoms of each collinear subsystem~\cite{Mong2010,Ma2026}.  It maps $\kk\to-\kk$, squares to $-1$ and reverses the hyperspin, $\Th\tau\,\vJ_y(\Th\tau)^{-1}=-\vJ_y$.  It is therefore the exact analogue of time reversal in a nonmagnetic crystal, with $\vJ_y$ in place of the conserved spin component.  The two blocks are its Kramers partners, and at the four symmetric points $\Gamma$, $X$, $M$, $Y$ it enforces the twofold degeneracy visible in Fig.~\ref{fig:model}(b).  The same operation fixes the parities of the coefficient functions: $h_0,h_1,\mathrm{Re}\,h_2$ are even in $\kk$, and $\mathrm{Im}\,h_2,h_3,h_D,h_Q$ are odd.  It also forces the Berry curvature of the two blocks to obey
\begin{equation}
\Om_{xy}^{(s)}(\kk)=-\Om_{xy}^{(-s)}(-\kk)
\quad\Longrightarrow\quad
C^{+}=-C^{-},
\label{eq:parity}
\end{equation}
where $C^{s}$ is the Chern number of the occupied band of block $s$.  This relation is the source of the vanishing charge Hall response derived below.

\prsec{Berry curvature of a block}  Each block is a two-level Hamiltonian with a single intermediate state, so its Berry curvature is fixed by the map $\kk\mapsto\nn^{(s)}(\kk)=\dd^{(s)}/|\dd^{(s)}|$ from the Brillouin zone to the unit sphere.  The curvature that drives the Hall response~\cite{Karplus1954,Jungwirth2002,Fang2003,Nagaosa2010} is, for the lower band of block $s$,
\begin{equation}
\Om_{xy}^{(s)}=\tfrac12\,\nn^{(s)}\!\cdot\!\bigl(\partial_x\nn^{(s)}\times\partial_y\nn^{(s)}\bigr)=\frac{\dd^{(s)}\!\cdot\!\bigl(\partial_x\dd^{(s)}\times\partial_y\dd^{(s)}\bigr)}{2\,|\dd^{(s)}|^{3}},
\label{eq:Om}
\end{equation}
with the opposite sign for the upper band.  Its integral over the Brillouin zone is the Chern number of the block,
\begin{align}
C^{s}&=\frac{1}{2\pi}\int_{\BZ}\ddk\,\Om_{xy}^{(s)} \nonumber \\
&=\frac{1}{4\pi}\int_{\BZ}\ddk\;\nn^{(s)}\!\cdot (\partial_x\nn^{(s)}\times\partial_y\nn^{(s)}),
\end{align}
\label{eq:Chern}
the winding number of that map.  It is an integer whenever $\nn^{(s)}$ is defined on the whole zone, so $C^{s}$ can change only where $\dd^{(s)}$ vanishes and the block gap closes.  

\prsec{Quantized hyperspin Hall response}  The velocity operator is $v^{a}=\hbar^{-1}\partial_{k_a}\mathcal{H}$.  Because $\vJ_y$ is conserved, the hyperspin current is the symmetrized operator
\begin{equation}
J^{a}=\tfrac12\{v^{a},\vJ_y\},
\qquad
(J^{a})_{nm}=\tfrac12\bigl(j_{y,n}+j_{y,m}\bigr)v^{a}_{nm}.
\label{eq:acomm}
\end{equation}
It is block diagonal and inside block $s$ equals $s(\hbar/2)v^{a}$.  Equation~(\ref{eq:acomm}) is the Noether current of the conserved hyperspin: the continuity equation $\partial_t J_y+\partial_a J^{a}=0$ holds with this current, so the current is fixed up to an improvement term that drops out of the conductance.  The ambiguity of the spin current in systems without spin conservation, where only the divergence is defined~\cite{Shi2006}, is absent here.

\begin{figure*}[t]
\includegraphics[width=0.93\textwidth]{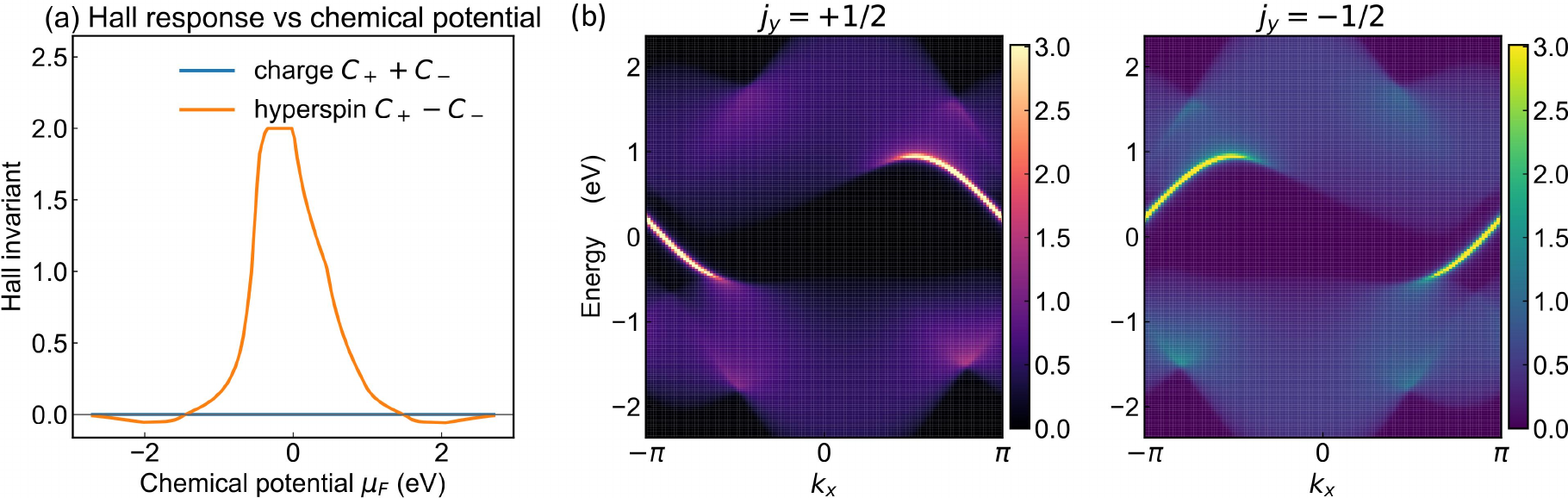}
\caption{Hyperspin Berry curvature and the anomalous Hall response.  (a) Bulk invariants $C^{+}+C^{-}$ and $C^{+}-C^{-}$ against the chemical potential at $m=0.5$\,eV with $t_2=1.0$\,eV, $v_2=0.90$\,eV, inside the topological window, with the remaining parameters of Eq.~(\ref{eq:model}).  The charge combination vanishes identically at every filling; the hyperspin combination is the coefficient of the quantized response and reaches $2$ only where both blocks are gapped, outside which one block is conducting and no plateau exists. (b) Semi-infinite edge spectral function $A_s(k_x,E)$ of the two hyperspin blocks $j_y=\pm1/2$ at the same parameters, showing the in-gap chiral edge states, which propagate in opposite directions.}
\label{fig:hall}
\end{figure*}

The current transports the magnetic moment of the Kramers doublet.  Within the doublet the moment is proportional to the hyperspin,
\begin{equation}
m^{a}=\frac{\mu_B}{\hbar}\,g^{ab}J^{b},
\label{eq:gtensor}
\end{equation}
where $g^{ab}$ is the $g$-tensor of the two states.  Because the response is generated by $J_y$, the relevant entry is $g^{yy}$.  Its spin part is $g_S^{yy}=2\cos(\theta/2)$, the projection of the field on the two local moments.  The orbital part does not enter this column: for a two-dimensional band the intrinsic orbital moment is proportional to the Berry curvature and points along $\hat{\bm z}$, so $g_L^{yy}=0$ and the orbital weight resides only in the transverse entry $g^{zy}$, which no response below samples.  The conserved current therefore carries a well-defined magnetic moment, with one moment quantum $g\mu_B$ per electron charge and $g\equiv g^{yy}=2\cos(\theta/2)$.  This is the conserved counterpart of the orbital currents now measured in metals~\cite{Choi2023,Go2023,Jo2024,Sala2022,Go2018,Bhowal2021}.

Linear response follows from the band curvature.  Since $J^{a}$ is proportional to $v^{a}$ within each block, the Berry curvature of the hyperspin current factorizes,
\begin{equation}
\Om^{j_y}_{xy,n}=j_{y,n}\,\Om_{xy,n},
\label{eq:factor}
\end{equation}
and the conductances are sums over blocks weighted by $j_y$.  For a filled band the charge and hyperspin Hall conductances are
\begin{equation}
\sigma^{c}_{xy}=\frac{e^{2}}{h}\bigl(C^{+}+C^{-}\bigr)=0,
\qquad
\sigma^{\hyp}_{xy}=\frac{\hbar}{2e}\frac{e^{2}}{h}\bigl(C^{+}-C^{-}\bigr).
\label{eq:hall}
\end{equation}
The charge channel vanishes identically: Eq.~(\ref{eq:parity}) gives opposite Chern numbers, and extrinsic contributions cancel as well when the disorder preserves $\Th\tau$.  The hyperspin channel does not cancel.  With $C^{\hyp}\equiv(C^{+}-C^{-})/2\in\mathbb{Z}$,
\begin{equation}
\sigma^{\hyp}_{xy}=\frac{\hbar}{e}\,\frac{e^{2}}{h}\,C^{\hyp},
\label{eq:hypchern}
\end{equation}
so the quantized object is the integer coefficient $C^{\hyp}$, and the Hall response is $C^{\hyp}$ times $e/2\pi$.  Equivalently, threading one flux quantum through the sample pumps $g\mu_BC^{\hyp}$ of moment from one edge to the other while transporting zero charge.  At an edge the two blocks contribute $|C^{+}|$ and $|C^{-}|$ chiral modes of opposite velocity, so the net charge current vanishes while the hyperspin current does not (Fig.~\ref{fig:hall}); the edge itself is a helical metal with conductance $2|C^{\hyp}|e^{2}/h$ in the same window~\cite{Konig2007,Roth2009}.  The edge carries no net moment, because $\Th\tau$ pairs its two branches and both are equally occupied; what it carries is a moment current, opposite on the two edges.

Because $[\mathcal{H},\vJ_y]=0$ follows from the magnetic structure, this integer does not rest on the approximate conservation of $S_z$ as the spin Chern number of a quantum spin Hall insulator does.  The topology is fixed by the pair $(\Th\tau,\vJ_y)$ in the same way as the quantum spin Hall effect is fixed by $(\mathcal T,S_z)$~\cite{KaneMele2005,KaneMele2005b,Qi2006,Bernevig2006,HasanKane2010,QiZhang2011}.  $\Th\tau$ supplies the Kramers structure: it squares to $-1$ and reverses $j_y$, so the counterpropagating edge modes of the two blocks form a Kramers pair that no perturbation preserving $\Th\tau$ can gap, including perturbations that break $\mathrm U(1)$ hyperspin conservation.  Conservation of $\vJ_y$ supplies more: it makes $C^{\pm}$ separately integers, so the invariant is the integer $C^{\hyp}$ itself~\cite{Sheng2006,Prodan2009}, of which the parity $\nu=C^{\hyp}\,\mathrm{mod}\,2$ of the $\mathbb{Z}_2$ classification~\cite{KaneMele2005b} is the reduction.  The resulting hierarchy is $\mathbb{Z}\supset\mathbb{Z}_2$.  A $p$-wave inter-block coupling $V(\kk)J_x$ with $V(-\kk)=-V(\kk)$ breaks $\mathrm U(1)$ while preserving $\Th\tau$, leaving $\nu$ and the helical edge conduction intact; breaking $\Th\tau$ as well destroys both.

\prsec{Minimal model and phase diagram}  To realize this mechanism, consider a single-orbital square lattice with
\begin{equation}
\begin{aligned}
h_1&=t_1C, & h_2&=m+t_2C+\ii v_2S_{-},\\
h_3&=\lambda S_{-}, & h_{4,5}&=m_{4,5}S_{+},
\end{aligned}
\label{eq:model}
\end{equation}
where $C=\cos k_x+\cos k_y$, $S_{\pm}=\sin k_x\pm\sin k_y$, $h_D=\tfrac12(h_4+h_5)$ and $h_Q=\tfrac12(h_4-h_5)$.  The hopping $t_1$ enters $d_z$, $m$ and $t_2$ are the sublattice hybridization and its second-neighbor extension, $v_2$ is a $p$-wave hopping in $d_y$, $\lambda$ is the altermagnetic inter-subsystem spin-flip term, and $m_{4,5}$ are the intra-subsystem spin-flip couplings.  The parameter
\begin{equation}
\mu=\tfrac12(m_4-m_5)
\label{eq:mu}
\end{equation}
measures the inequivalence of the two magnetic subsystems.  In terms of these parameters Eq.~(\ref{eq:dvec}) becomes
\begin{equation}
\dd^{(s)}=\bigl(m+t_2C+s\lambda S_{-},\;-v_2S_{-},\;t_1C+s\mu S_{+}\bigr).
\label{eq:dminimal}
\end{equation}
The two blocks differ only in the sign of the altermagnetic term $\lambda S_{-}$ and of the antisymmetric coupling $\mu S_{+}$, so a non-zero $\mu$ opens a topological window whose sign is set by the sign of $m$.

The gap of block $s$ closes where the three components of Eq.~(\ref{eq:dminimal}) vanish simultaneously:
\begin{equation}
m+t_2C+s\lambda S_{-}=0,\qquad v_2S_{-}=0,\qquad t_1C+s\mu S_{+}=0.
\label{eq:gapclose}
\end{equation}
The second condition forces $\sin k_x=\sin k_y$, so closings lie on the lines $k_y=k_x$ and $k_y=\pi-k_x$.  On $k_y=\pi-k_x$ one has $C=0$ and $S_{+}=2\sin k_x$, so the closing requires $\sin k_x=0$ and $m=0$: it sits at $X=(\pi,0)$ or $Y=(0,\pi)$, where $|\dd^{(s)}|=|m|$.  On $k_y=k_x$ one has $C=2\cos k$ and $S_{+}=2\sin k$; eliminating $k$ gives the boundary driven by sublattice inequivalence,
\begin{equation}
m_c=\frac{2t_2|\mu|}{\sqrt{t_1^{2}+\mu^{2}}}.
\label{eq:mc}
\end{equation}
At $m=\pm m_c$ the two blocks close at $\pm(k_0,k_0)$ with $\cos k_0=-m_c/(2t_2)$, that is $k_0=\pi-\arctan(|t_1|/\mu)$ at $m=+m_c$ and $k_0=\arctan(|t_1|/\mu)$ at $m=-m_c$, a generic point rather than a symmetric one.  The Chern numbers therefore change only at $m=0$ and $|m|=m_c$:
\begin{equation}
C^{+}=-C^{-}=
\begin{cases}
-1, & -m_c<m<0,\\
+1, & \phantom{-}0<m<m_c,\\
\phantom{+}0, & |m|>m_c.
\end{cases}
\label{eq:chern}
\end{equation}
The system is a quantum hyperspin Hall insulator with $|C^{\hyp}|=1$ inside the window $|m|<m_c$ and a trivial insulator outside (Fig.~\ref{fig:phase}).  Figure~\ref{fig:S1} of the Supplemental Material maps the curvature that produces these integers for six masses across the transition: the curvature is concentrated where the block gap is smallest and reverses sign together with $C^{+}$.  Between the two boundaries each edge carries two in-gap branches whose crossing $\Th\tau$ pins at $k_x=0$ or $\pi$, and none outside.  The window is open whenever the two subsystems are inequivalent.  The symmetric point $m=0$ is itself a boundary with the gap closing at $X$, so a crystal symmetric by construction needs only a small asymmetry, of either sign, whose sign fixes that of $C^{\hyp}$; $m_c\simeq t_2$ shows the asymmetry it tolerates.  A candidate must supply $\mu\neq0$ and a $\mu/t_1$ large enough to widen the window; both follow from the splittings measured by ARPES.  Since $m_c\simeq t_2$ over a broad range of parameters, an offset of a few tenths of an eV already lies inside.

The two phase boundaries are also the two kinds of domain wall.  The two sides of $m=0$ carry opposite $C^{\hyp}$, so a wall between them is a Chern-number interface inside the bulk.  Across it each block changes its Chern number by $\Delta C_s$, and the interface binds $|\Delta C_s|$ chiral modes~\cite{JackiwRebbi1976,CallanHarvey1985} whose sense is fixed by $s$; the wall is therefore a helical conductor with conductance $2|\Delta C^{\hyp}|e^{2}/h$.  The count differs between the two walls.  At $m=0$ the gap closes at $X$ and $Y$ simultaneously, so $\Delta C^{\hyp}=2$ and the wall carries two pairs, $4e^{2}/h$.  The wall between a topological and a trivial domain at $|m|=m_c$, with a single closing at $\pm(k_0,k_0)$, carries one pair, $2e^{2}/h$.  The ratio $2{:}1$ separates the two walls without a measurement of $C^{\hyp}$ itself.  A wall also has bulk moments on both sides, so it is free of the surface reconstruction that can gap an edge.  The only requirement is that $\Th\tau$ map the wall onto itself, which holds whenever $\tau$ lies in the wall plane, an orientation that field training can select.

\begin{figure}[t]
\includegraphics[width=\columnwidth]{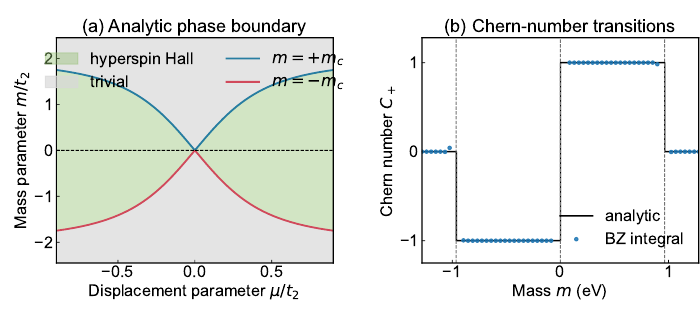}
\caption{Topological phase diagram of the minimal model.  (a) Analytic phase boundary $|m|=m_c$ of Eq.~(\ref{eq:mc}) in the $(m/t_2,\mu/t_2)$ plane: green region refers to the topological hyperspin Hall region $|m|<m_c$; grey region is trivial region.  (b) Chern number $C^{+}$ vs $m$: solid lines refer to Eq.~(\ref{eq:chern}), dots represent the Brillouin-zone integral, and dashed lines denote $m=\pm m_c$ and $m=0$.}  
\label{fig:phase}
\end{figure}

\prsec{Field response and experimental identification}  The moments define two natural axes: the bisector $\nn_\parallel\propto\hat{\bm M}_A+\hat{\bm M}_B$ and the normal $\nn_\perp\propto\hat{\bm M}_A\times\hat{\bm M}_B$.  A uniform magnetic field along $\nn_\parallel$ couples to both subsystems with one coefficient,
\begin{equation}
\mathcal H_B=-\lambda\vJ_y,\qquad \lambda=\frac{g\mu_BB}{\hbar},\qquad g=2\cos(\theta/2).
\label{eq:zeeman}
\end{equation}
Since $\vJ_y$ is constant on a block, the field shifts the two blocks in opposite directions.  It acts exactly as $h_D$: it moves the edge crossing and opens no gap, and it quenches when $g\mu_BB=2\min_{\bm k}|\dd^{(s)}|$.  The measured quenching field therefore determines $\cos(\theta/2)$ once the gap is taken from ARPES (Secs.~S2 and S5).  A field along $\nn_\perp$ couples instead through the spin component along that normal, which is off diagonal in $j_y$.  It breaks $\mathrm U(1)$ hyperspin conservation while preserving $\Th\tau$, so it too only moves the crossing.  The two invariants thus answer to the field differently: $C^{\hyp}$ requires $\mathrm U(1)$ conservation, which a component along $\nn_\perp$ breaks at first order, whereas the $2e^{2}/h$ edge and the $\mathbb{Z}_2$ parity rest on $\Th\tau$, which no uniform field breaks.

The edge and the bulk respond to different probes.  At ideal contacts the helical edge gives a two-terminal conductance $2e^{2}/h$ and a nonlocal resistance $h/2e^{2}$ in a six-terminal geometry, independent of edge length and of the Fermi level within the gap; a chiral edge has no upstream mode, so its nonlocal signal vanishes.  A field gradient supplies the bulk counterpart.  The Zeeman energy $-\mu_Bg^{ab}J^{b}B_a/\hbar$ shifts the two blocks in opposite directions, so a spatial gradient $\partial_bB$ acts as opposite potentials on the two blocks and drives a charge current
\begin{equation}
j_c=-C^{\hyp}g\,\frac{e\mu_B}{h}\,\varepsilon^{ab}\partial_bB,
\label{eq:gradient}
\end{equation}
where $\varepsilon^{ab}$ is the unit antisymmetric tensor.  This is the counterpart of the uniform-field response: a uniform electric field shifts both blocks equally and produces only the moment current, while a field gradient shifts them oppositely and converts the same integer into charge current.  The current is divergence-free, so it cannot be drawn off at contacts.  Around a localized gradient it forms bound loops whose magnetic moment scales as $j_cL^{3}$ for a region of linear size $L$.  The gradient current reverses with $\partial_bB$ and vanishes in the trivial phase, which distinguishes it from the ordinary Lorentz response of the same geometry.

A magnetic contact gives a third, local probe.  Because it passes only one projection of the physical spin, it transmits one Kramers branch and the two-terminal conductance falls from $2e^{2}/h$ to $e^{2}/h$.  The contact couples to $\bm S$ rather than to $\vJ_y$, so the residual departure from $e^{2}/h$ measures the mismatch between the two, set by $\gamma(\kk)$ and the canting.  The edge conductance measures $|C^{\hyp}|$, the only material input, $\cos(\theta/2)$, follows from the quenching field or from x-ray dichroism, and the field-gradient current reverses with the sign of $C^{\hyp}$.

\prsec{Discussion}  The results in this work hold for any lattice and any number of orbitals, because the derivation uses only symmetric properties of the magnetic group.  Each subsystem couples only through a collinear exchange field, with no spin-orbit coupling to tie the two axes together, so a spin axis exists within each subsystem.  The two axes are coplanar, so one hyperspin axis serves both.  The magnetic group contains an antiunitary $\Th\tau$ that carries every magnetic atom onto one with reversed moment, reverses $\vJ_y$ and squares to $-1$.  Any crystal with these properties has $[\mathcal{H},\vJ_y]=0$ at every $\kk$ and a block-diagonal Hamiltonian, so the gapped phases obey $C^{+}=-C^{-}$; $C^{\hyp}$ and the $\mathbb{Z}_2$ invariant are properties of the magnetic group rather than of the hoppings.

A quantum hyperspin Hall insulator carries no charge Hall signal by construction.  The linear response left is the one weighted by the hyperspin projection $s$, and a field gradient converts it into the charge current of Eq.~(\ref{eq:gradient}).  The edge conductance is the direct transport consequence; the field-gradient current is its bulk counterpart.  Disorder that does not mix the blocks leaves the quantization intact, since each block is an independent Chern insulator.  Inter-block scattering breaks $\vJ_y$ and destroys the integer, leaving only $\nu$, as spin-orbit scattering does in the quantum spin Hall effect~\cite{KaneMele2005,Qi2006}. The quantum hyperspin Hall insulator extends the topological classification of compensated magnets from collinear spins to coplanar noncollinear moments.

\begin{acknowledgments}
This work is supported by the National Natural Science Foundation of China (Grant No. 12304217), the National Key Research and Development Program of China (Grant No. 2024YFA1410300), the Natural Science Foundation of Hunan Province (Grant No. 2025JJ60002), and the Fundamental Research Funds for the Central Universities from China (Grant No. 531119200247). We used large language models to assist with coding, manuscript editing, and analytical derivations.
\end{acknowledgments}

\clearpage

\onecolumngrid

\begin{center}
{\large\bfseries Supplemental Material}\\[3pt]
{\itshape Quantum hyperspin Hall insulator}
\end{center}

\vspace{0.4em}

\setcounter{figure}{0}
\renewcommand{\thefigure}{S\arabic{figure}}

The Supplemental Material gives the algebra of the block decomposition and the Berry curvature, the physical spin and the $g$-tensor, the gap closings, phase boundaries, and domain walls, the edge spectrum and termination, and the field-gradient response and hyperspin transport.
\vspace{0.4em}
\smsec{S1. Block structure, effective time reversal, and Berry curvature}

We write the Hamiltonian as a $2\times2$ matrix of $2\times2$ blocks in the sublattice index, $\mathcal{H}=h_0\mathbb{I}_4+\sum_{\alpha\beta} \bigl(a_{\alpha\beta}\mathbb{I}_2+b_{\alpha\beta}\sigma_y\bigr) \otimes\ket{\alpha}\bra{\beta}$, where $\alpha,\beta=A,B$ and the second factor acts on the spin.  Since $\vJ_y=(\hbar/2)\mathbb{I}_2\otimes\sigma_y$, the condition $[\mathcal{H},\vJ_y]=0$ is equivalent to $[a_{\alpha\beta}\mathbb{I}_2+b_{\alpha\beta}\sigma_y,\sigma_y]=0$ for every pair $(\alpha,\beta)$, which holds identically.  The eight real functions $a_{AA},a_{BB},b_{AA},b_{BB}$ and the two complex functions $a_{AB},b_{AB}$ are therefore the complete solution.  Writing $a_{AA}=\tfrac12(a_{AA}+a_{BB})+h_1$ and $a_{BB}=\tfrac12(a_{AA}+a_{BB})-h_1$, absorbing the common part into $h_0$, and setting $b_{AA}=h_4$, $b_{BB}=h_5$, $a_{AB}=h_2$, $b_{AB}=h_3$, one recovers Eq.~(\ref{eq:H}); hermiticity of the off-diagonal blocks gives $a_{BA}=a_{AB}^{*}$ and $b_{BA}=b_{AB}^{*}$, and of the diagonal ones the reality of $h_0,h_1,h_4,h_5$.  No further term is permitted, so Eq.~(\ref{eq:H}) carries all eight real functions of $\kk$ that a hyperspin altermagnet admits.  In the sublattice basis, with the spin quantized along the local moments, it is the matrix
\begin{equation}
\mathcal{H}(\kk)=h_0\,\mathbb{I}_4+
\begin{pmatrix}
 h_1 & -\ii h_4 & h_2 & -\ii h_3\\
 \ii h_4 & h_1 & \ii h_3 & h_2\\
 h_2^{*} & -\ii h_3^{*} & -h_1 & -\ii h_5\\
 \ii h_3^{*} & h_2^{*} & \ii h_5 & -h_1
\end{pmatrix},
\end{equation}
whose four blocks are the $a_{\alpha\beta}\mathbb{I}_2+b_{\alpha\beta}\sigma_y$ written above, with $h_4=h_D+h_Q$ and $h_5=h_D-h_Q$.

In the minimal model of Eq.~(\ref{eq:model}) the coefficient functions have a direct reading.  $h_0$ is an on-site energy, common to both blocks and therefore invisible to every response above; $h_1=t_1C$ is a second-neighbour hopping, which enters $\dd^{(s)}$ as $d_z$; $\mathrm{Re}\,h_2=m+t_2C$ is the $A$-$B$ hybridization and enters as $d_x$; $\mathrm{Im}\,h_2=v_2S_{-}$ is a $p$-wave hopping and enters as $d_y$; $h_3=\lambda S_{-}$ is the inter-subsystem spin-flip (altermagnetic) term, which enters both $d_x$ and $d_y$, with a sign that follows $s$; and $h_4=m_4S_{+}$, $h_5=m_5S_{+}$ are the intra-subsystem spin-flip couplings of $A$ and $B$, entering as $h_D+h_Q$ and $h_D-h_Q$.  Under $\kk\to-\kk$ the functions $h_0$, $h_1$ and $\mathrm{Re}\,h_2$ are even, and $\mathrm{Im}\,h_2$, $h_3$, $h_4$, $h_5$ odd; these are the parities used in Eq.~(\ref{eq:parity}).

The eigenvectors of $\sigma_y$ are $(1,\pm\ii)^{T}/\sqrt2$, so the transformation $U=\mathbb{I}_2\otimes(\ket{+},\ket{-})$ sends $\sigma_y\to\mathrm{diag}(1,-1)$ and brings the Hamiltonian to Eq.~(\ref{eq:blocks}) with
\begin{equation}
M_s={}(h_0+s\,h_D)\,\mathbb{I}_2+(h_1+s\,h_Q)\,\sigma_z+\bigl(\mathrm{Re}\,h_2+s\,\mathrm{Re}\,h_3\bigr)\sigma_x
-\bigl(\mathrm{Im}\,h_2+s\,\mathrm{Im}\,h_3\bigr)\sigma_y,
\end{equation}
whose traceless part reproduces Eq.~(\ref{eq:dvec}) once the shift $(h_0+s\,h_D)\mathbb{I}_2$ is removed.

For the effective time reversal, the operation $U_{\Th}\mathcal{H}^{*}(\kk)U_{\Th}^{\dg}=\mathcal{H}(-\kk)$ with $U_{\Th}=\mathbb{I}_2\otimes(-\ii\sigma_y)$ holds for real $h_3$ (for complex $h_3$ after a $\tau$-dependent gauge phase) and yields the parities quoted in the text; the half translation does not appear explicitly in $U_{\Th}$ because it is absorbed into the folded basis of the two subsystems.  The matrix $U_{\Th}$ is real, so
\begin{equation}
U_{\Th}U_{\Th}^{*}=U_{\Th}^{2}=-\mathbb{I},
\end{equation}
and the operation squares to minus one.  It reverses the hyperspin because $\vJ_y$ is purely imaginary and commutes with $U_{\Th}$,
\begin{equation}
\Th\tau\,\vJ_y(\Th\tau)^{-1}=U_{\Th}\vJ_y^{*}U_{\Th}^{\dg}=-\vJ_y,
\end{equation}
so the two blocks are exchanged and form a Kramers pair; at the points where $\kk$ equals $-\kk$ modulo a reciprocal vector every level is at least twofold degenerate, which is the degeneracy seen at $\Gamma$, $X$, $M$, $Y$ in Fig.~\ref{fig:model}(b).

Once the Hamiltonian is block diagonal, the Berry curvature of a block follows from the same two-level structure.  With $\nn^{(s)}=\dd^{(s)}/|\dd^{(s)}|=(\sin\Th\cos\Ph,\sin\Th\sin\Ph,\cos\Th)$, the eigenstates of $\nn^{(s)}\!\cdot\!\bm{\sigma}$ are $\ket{u_{+}}=(\cos\tfrac{\Th}{2},\,\ee^{\ii\Ph}\sin\tfrac{\Th}{2})^{T}$ and $\ket{u_{-}}=(-\sin\tfrac{\Th}{2},\,\ee^{\ii\Ph}\cos\tfrac{\Th}{2})^{T}$.  The Berry connection of the lower band is $A_a=\ii\bra{u_{-}}\partial_{k_a}u_{-}\rangle=-\cos^{2}\tfrac{\Th}{2}\,\partial_a\Ph$, so that
\begin{equation}
\Om^{(s)}_{xy}=\partial_x A_y-\partial_y A_x
=\tfrac12\,\nn^{(s)}\!\cdot\!\bigl(\partial_x\nn^{(s)}\times\partial_y\nn^{(s)}\bigr),
\end{equation}
which is the first form of Eq.~(\ref{eq:Om}).  Writing $\dd^{(s)}=|\dd^{(s)}|\nn^{(s)}$ and using $\partial_a\nn=(\partial_a\dd-(\nn\!\cdot\!\partial_a\dd)\nn)/|\dd|$ together with the antisymmetry of the cross product turns this into the second form of Eq.~(\ref{eq:Om}).  The curvature is the Jacobian of the map $\kk\mapsto\nn^{(s)}$, so its integral over the zone is the winding number of that map, Eq.~(\ref{eq:Chern}), an integer whenever $\nn^{(s)}$ is defined on the whole zone; a gap closing, where $\nn^{(s)}$ is undefined at a point, is the only place at which $C^{s}$ can change.

\smsec{S2. The physical spin and the $g$-tensor}

The hyperspin and the physical spin are distinct operators.  In the basis $(\ket{u_{A}^{\uparrow}},\ket{u_{A}^{\downarrow}},\ket{u_{B}^{\uparrow}},\ket{u_{B}^{\downarrow}})$, referred to the frame of subsystem $A$, the hyperspin is the direct sum of the two subsystem spins, the second carried into that frame by a rotation by $\theta$ about $\hat{\bm y}$,
\begin{equation}
J_{a}=\frac{\hbar}{2}
\begin{pmatrix}\sigma_{a}&0\\0&R\,\sigma_{a}R^{\dg}\end{pmatrix},
\qquad R=e^{-\ii\theta\sigma_{y}/2},
\end{equation}
that is, explicitly,
\begin{equation}
J_{x}=\frac{\hbar}{2}
\begin{pmatrix}0&1&0&0\\1&0&0&0\\0&0&-\sin\theta&\cos\theta\\0&0&\cos\theta&\sin\theta\end{pmatrix},
\qquad
J_{z}=\frac{\hbar}{2}
\begin{pmatrix}1&0&0&0\\0&-1&0&0\\0&0&\cos\theta&\sin\theta\\0&0&\sin\theta&-\cos\theta\end{pmatrix},
\end{equation}
while $J_{y}=(\hbar/2)\mathbb{I}_2\otimes\sigma_{y}$ carries no $\theta$ at all, because a rotation about $\hat{\bm y}$ leaves $\sigma_{y}$ invariant.  This is the matrix form of Ref.~\cite{Ma2026}, with $\theta$ the angle between the two local axes.  The $\theta$ blocks of $J_{x}$ and $J_{z}$ show where the two frames fail to coincide, and they are also why these two components do not conserve the hyperspin quantum number: $\sigma_{x}$ and $\sigma_{z}$ are off diagonal in the eigenbasis of $\sigma_{y}$ and connect block $s$ to block $-s$, whereas $J_{y}$ is diagonal there and $[\mathcal{H},J_{y}]=0$ term by term, because the exchange field of each subsystem lies along its own local axis and the spin content of Eq.~(\ref{eq:H}) is exhausted by $\mathbb{I}_2$ and $\sigma_{y}$.

The physical spin refers each subsystem to the laboratory frame rather than one subsystem to the other.  Its evaluation is complicated by the nonorthogonality of the basis.  The orbital states of the two subsystems overlap, $\gamma(\kk)=\langle u_{A,\kk}|u_{B,\kk}\rangle\neq0$, and the spin states are quantized along different axes, $\langle\uparrow_{A}|\uparrow_{B}\rangle=\cos(\theta/2)$ and $\langle\uparrow_{A}|\downarrow_{B}\rangle=-\sin(\theta/2)$, so the overlap matrix is
\begin{equation}
\mathcal G=\begin{pmatrix}\mathbb{I}_2 & \gamma\,\mathcal R\\[2pt] \gamma\,\mathcal R^{\dg} & \mathbb{I}_2\end{pmatrix},
\qquad
\mathcal R=\begin{pmatrix}\cos\frac{\theta}{2} & -\sin\frac{\theta}{2}\\[2pt] \sin\frac{\theta}{2} & \cos\frac{\theta}{2}\end{pmatrix}=R,
\end{equation}
up to a phase in $\gamma$ that a gauge of the two orbital states absorbs.  In a nonorthonormal basis the coefficient matrix $M$ of an operator is orthogonalized as $\mathcal G^{-1/2}M\mathcal G^{-1/2}$, so a term that is diagonal in the subsystems acquires inter-subsystem blocks proportional to $\gamma\cos(\theta/2)$ and $\gamma\sin(\theta/2)$ to first order in $\gamma$.  Together with the canting, this makes the spin of an eigenstate depend on $\kk$.

In an eigenstate of block $s$ every site is in the local state $\ket{s}$, so the two contributions add as ordinary vectors,
\begin{equation}
\langle\bm S\rangle_{\kk s}=\frac{\hbar}{2}\,s
\Bigl[|u_{A}|^{2}\hat{\bm y}_{A}+|u_{B}|^{2}\hat{\bm y}_{B}\Bigr]+\mathcal O(\gamma),
\label{eq:Smean}
\end{equation}
with $|u_{A,B}|^{2}$ the sublattice weights of the eigenvector of Eq.~(\ref{eq:dvec}).  Its component along the bisector is fixed, $\langle S_{\parallel}\rangle=(\hbar/2)s\,c_{\theta}$, but the component along $\hat{\bm z}$, the lattice normal, is not:
\begin{equation}
\langle S_{z}\rangle_{\kk s}=\frac{\hbar}{2}\,s\,s_{\theta}
\bigl(|u_{A}|^{2}-|u_{B}|^{2}\bigr)
=\frac{\hbar}{2}\,s\,s_{\theta}\,\frac{h_{1}+s\,h_{Q}}{|\dd^{(s)}|}.
\label{eq:Sperp}
\end{equation}
It sweeps $\pm(\hbar/2)s_{\theta}$ as $\dd^{(s)}$ covers its Bloch sphere and vanishes where the two sublattices enter with equal weight.  The spin therefore precesses in the moment plane with $\kk$: it is not a good quantum number, and no component reaches $\pm\hbar/2$ except in the collinear limit $\theta\to0$.

The moment that the hyperspin current transports is fixed within the doublet by its transform under rotations.  Since $\bm\mu=\mu_{B}(\bm L+2\bm S)/\hbar$ is a vector, Wigner-Eckart reduces it to a linear combination of the generators $\vJ$, and the coefficients form the $g$-tensor,
\begin{equation}
g^{ab}=\frac{1}{\hbar}\,
\mathrm{Tr}\bigl[\sigma^{b}P\,(L^{a}+2S^{a})\,P\bigr],
\end{equation}
with $P$ the projector onto the doublet and $\sigma^{b}$ acting on its two states.  The spin part follows from Eqs.~(\ref{eq:Smean}) and (\ref{eq:Sperp}).  Because only $J_{y}$ is conserved, the $y$ column is the one that enters the response, and
\begin{equation}
g_{S}^{yy}=2c_{\theta},\qquad
g_{S}^{zy}=2s_{\theta}\,\frac{h_{1}+s\,h_{Q}}{|\dd^{(s)}|},
\label{eq:gS}
\end{equation}
where $c_\theta=\cos(\theta/2)$ and $s_\theta=\sin(\theta/2)$.  The isotropic part is fixed by $c_{\theta}$; the transverse part, maximal where the eigenstate is sublattice polarized and zero where $|u_{A}|=|u_{B}|$, follows from the matrix elements of Eq.~(\ref{eq:H}).  At $\theta=0$ Eq.~(\ref{eq:gS}) reduces to $g_{S}^{yy}=2$, the free-electron value, and the transverse part vanishes with $s_{\theta}$.

The orbital part is fixed by the same $\dd^{(s)}$.  For a two-band block the intrinsic orbital moment of band $n$ is proportional to its Berry curvature~\cite{Xiao2010}, $\bm m_{L,n}=-(e|\dd^{(s)}|/\hbar)\bm\Om^{(s)}_{n}$, where $\bm\Om^{(s)}_{n}$ is the curvature of Eq.~(\ref{eq:Om}) for band $n$ and points along $\hat{\bm z}$.  Because it points along $\hat{\bm z}$, the orbital moment contributes only to the transverse entries of the $g$-tensor and not to the conserved column: $g_{L}^{yy}=0$, so the $y$ column has no orbital weight and $g^{yy}=2\cos(\theta/2)$ is purely spin.  Intra-atomic matrix elements between the orbitals forming the doublet, absent for one orbital per sublattice, add to the orbital part but not to this conclusion.  The part of $g$ that depends on $\kk$ therefore does not enter the responses considered here.

\smsec{S3. Gap closings, phase boundaries, and domain walls}

Equation~(\ref{eq:gapclose}) requires all three components of $\dd^{(s)}$ to vanish at once.  The second of the three conditions leaves the two lines on which $\sin k_x=\sin k_y$, namely $k_y=k_x$ and $k_y=\pi-k_x$.  On $k_y=k_x$ the remaining two conditions read $m+2t_2\cos k=0$ and $t_1\cos k+s\mu\sin k=0$; eliminating $k$ with $\cos^{2}k+\sin^{2}k=1$ gives
\begin{equation}
\frac{m^{2}}{t_2^{2}}\Bigl(1+\frac{t_1^{2}}{\mu^{2}}\Bigr)=4,
\end{equation}
which is Eq.~(\ref{eq:mc}), with the closing at $\cos k_0=-m_c/(2t_2)$.  On $k_y=\pi-k_x$ one has $C=0$ and $S_+=2\sin k_x$, so the closing requires $m=0$ together with $\sin k_x=0$, i.e.\ $X=(\pi,0)$ or $Y=(0,\pi)$; the closing at $m=0$ therefore sits at a symmetric point while the one at $|m|=m_c$ does not.

Between the closing lines the block is gapped, so $C^{s}$ is an integer that can change only at $m=0$ and $m=\pm m_c$; for $|m|>m_c$ the field $\nn^{(s)}$ is deformable to a constant, hence $C^{s}=0$, and each closing line carries one unit of degree.  A Fukui-Hatsugai-Suzuki evaluation~\cite{Fukui2005} on a $161\times161$ grid reproduces Eq.~(\ref{eq:chern}) and gives $|C^{+}+C^{-}|<10^{-15}$.

The curvature that produces these integers is plotted in Fig.~\ref{fig:S1} for six masses across the transition.

\begin{figure}[t]
\includegraphics[width=\columnwidth]{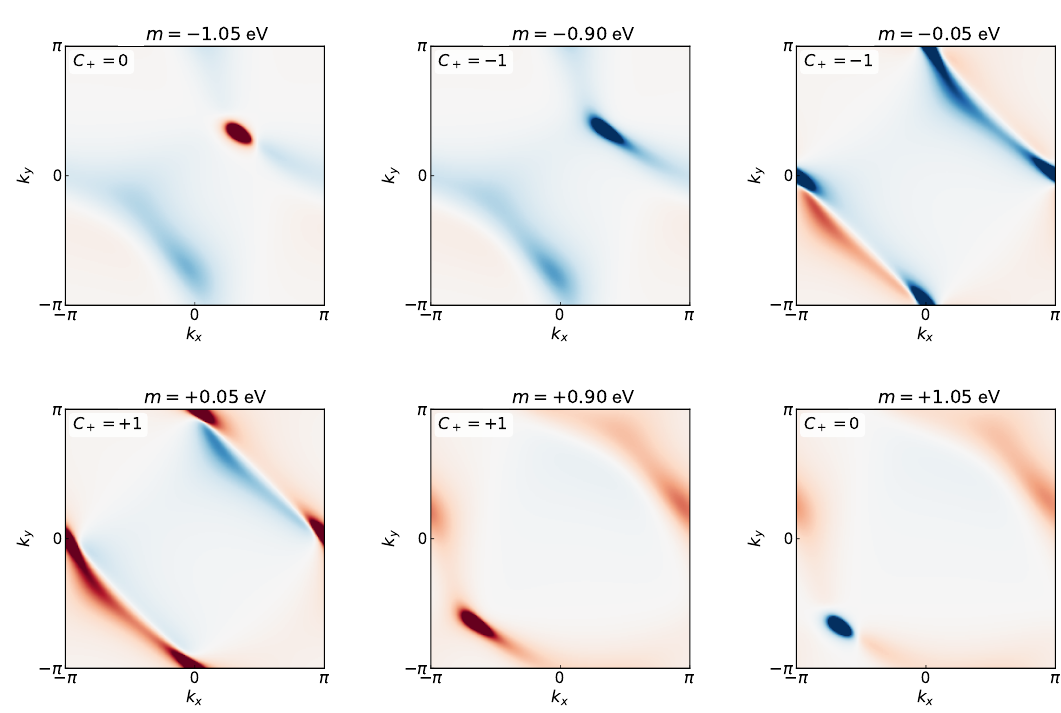}
\caption{Berry curvature $\Om^{(+)}_{xy}$ of the $j_y=+\hbar/2$ block in the Brillouin zone, for the six masses of Fig.~\ref{fig:phase};
the panel labels follow that figure.  The curvature is concentrated where the block gap is smallest, and its dominant region
reverses sign between the $C^{+}=-1$ and $C^{+}=+1$ phases.}
\label{fig:S1}
\end{figure}

The two boundaries are also the two kinds of domain wall.  Let $m$ vary along $x$ from $-m_0$ to $+m_0$ across a wall, all other parameters fixed.  The Chern number of a block on either side is the curvature integrated over the half zone, so its difference can be read as a spectral flow: every chiral branch crossing the Fermi level inside the wall contributes one unit with the sign of its velocity,
\begin{equation}
\Delta C_s=\int\frac{\ddk}{2\pi}\,
\bigl[\Om^{(s)}_{xy}(x\to+\infty)-\Om^{(s)}_{xy}(x\to-\infty)\bigr]
=\sum_{\rm wall}\mathrm{sgn}(v).
\end{equation}
The number of chiral modes bound to the wall is therefore $|\Delta C_s|$, propagating in the sense of $\mathrm{sgn}(C_s)$.  Since $C^{+}=-C^{-}$ on both sides, the modes of the two blocks counterpropagate and the wall is a helical conductor of conductance $2|\Delta C^{\hyp}|e^{2}/h$.  The two walls of the phase diagram differ in this count.  At $m=0$ the block gap vanishes at $X$ and at $Y$ at once, both satisfy $\sin k_x=\sin k_y=0$, so each block changes its Chern number by two units, $|\Delta C^{\hyp}|=2$, and the wall carries two helical pairs, $4e^{2}/h$.  At $|m|=m_c$ the gap closes at the single pair $\pm(k_0,k_0)$, so $|\Delta C^{\hyp}|=1$ and the wall carries one pair, $2e^{2}/h$.  The ratio $2{:}1$ is a signature of the double closing at $m=0$ and needs no independent determination of $C^{\hyp}$.  Protection needs $\Th\tau$ to map the wall onto itself, that is $\tau$ to lie in the wall plane; such an orientation can be selected by field training, whereas the orientation of a crystal surface is fixed by the growth.  This is the practical advantage over an edge: the wall is surrounded by bulk moments on both sides, so the surface reconstruction that can gap a termination has no counterpart there, and the modes rest on the bulk symmetry alone.

\smsec{S4. Edge spectrum and termination}

A strip of width $W$ along $y$, with block $s$ in the Chern phase $C_s$, carries $|C_s|$ branches on each edge, of velocity sign fixed by $\mathrm{sgn}(C_s)$; since $C^{+}=-C^{-}$ the two blocks supply counterpropagating branches and the pair is helical.  For the minimal model the branches disperse linearly about the points where $\Th\tau$ pins them, $k_x=0$ and $k_x=\pi$, with $\varepsilon=\pm\hbar v|k_x-k_x^{0}|$ and $v$ of order $t_2a/\hbar$.

For ideal contacts the B\"uttiker equations~\cite{Buttiker1988} of a helical edge give a two-terminal conductance $2e^{2}/h$ and a nonlocal resistance $h/2e^{2}$ in a six-terminal geometry; a chiral edge has no upstream mode, so its nonlocal signal vanishes.  A Landauer argument gives $2\kappa_0T$ for the thermal conductance ($\kappa_0=\pi^{2}k_B^{2}/3h$) and a vanishing thermal Hall response, since the chiral central charge is zero, unlike a quantum anomalous Hall insulator, for which $\kappa_{xy}=\kappa_0T$.

The pinning is a consequence of the symmetry rather than of the model.  Because $U_{\Th}$ is independent of $\kk$ and the operation reverses $j_y$, $\Th\tau$ maps a branch of block $s$ at $k_x$ onto a branch of block $-s$ at $-k_x$ with the same energy.  A gap at the crossing would need a mass even in $\kk$ and off diagonal in the block index; such a term is $\Th\tau$-odd, because $\vJ_x$ reverses under the $\pi$ rotation that $\Th\tau$ contains, and so is not a term the crystal admits.  The inter-block coupling that $\Th\tau$ does allow carries $V(-\kk)=-V(\kk)$: odd in $\kk$, it displaces the crossing from $k_x^{0}$, the two blocks acquiring masses of opposite sign, without opening a gap.  This is the $\mathbb Z\supset\mathbb Z_2$ hierarchy of the text.

A physical cut breaks the half translation, so the argument applies only to a termination that preserves $\Th\tau$: one whose normal is perpendicular to $\tau$, so that $\tau$ maps the surface plane onto itself.  The noncollinearity adds a second and independent obstruction: the two subsystems carry their moments along different directions, so a generic cut leaves an uncompensated surface magnetization, and the exchange field of the surface layer acts on the edge branches exactly as the block mass does, with a sign that alternates between the two terminations.  Neither obstruction touches the bulk invariant, and neither has a counterpart at a domain wall.

\smsec{S5. Field-gradient response and hyperspin transport}

The field-gradient response follows from three inputs: how the field couples, what energy a wavepacket carries, and how the filled bands are occupied.  Only the component of $\bm B$ along $\nn_\parallel$, the bisector of the two moments, enters the doublet, as $-\lambda\vJ_y$ with $\lambda=g\mu_BB/\hbar$ and $g\equiv g^{yy}=2\cos(\theta/2)$, the cosine being the projection of the field on each local moment.  A component along the normal to the moment plane enters through the spin component along that normal, which is not block diagonal; it mixes the two blocks, and the moment of the doublet is then no longer $g\mu_BJ_y/\hbar$.  A wavepacket in block $s$ carries $j_y=s\hbar/2$, hence moment $m_y=\tfrac12sg\mu_B$ and, in a field $B(\bm r)$, the energy
\begin{equation}
\tilde\varepsilon_s(\kk,\bm r)=\varepsilon_s(\kk)-\tfrac12sg\mu_BB(\bm r).
\label{eq:Etild}
\end{equation}
The force is the gradient of this energy, $\bm F_s=-\nabla_{\bm r}\tilde\varepsilon_s=\tfrac12sg\mu_B\nabla B$.  Both blocks must be filled to one Fermi level, which is the condition $|h_D(\kk)|<|\dd^{(s)}(\kk)|$ used in the main text.

The semiclassical equations~\cite{ChangNiu1996,SundaramNiu1999,Xiao2005} are $\dot{\bm r}=\hbar^{-1}\partial_{\bm k}\tilde\varepsilon_s-\dot{\bm k}\times\bm\Om_s$ and $\hbar\dot{\bm k}=\bm F_s$.  Because the perturbation is static, the $\bm\Om_t$ term of a time-dependent Hamiltonian is absent, and because the band is filled the ordinary velocity contributes nothing: $\bm v_s=\hbar^{-1}\partial_{\bm k}\varepsilon_s$ is the gradient of a periodic function, so $\int_{\BZ}\bm v_s\ddk=0$ at $f=1$.  Only the anomalous term survives, which makes the response an integral of the curvature rather than of the dispersion; for a partially filled band the gradient response would not be quantized.

We use the convention in which a filled band of Chern number $C_s=(2\pi)^{-1}\int_{\BZ}\Om_s\ddk$ has $\sigma_{xy}=C_se^{2}/h$, that is, $\bm v^{\rm anom}_s=+\hbar^{-1}\bm F_s\times\bm\Om_s$.  This is the convention of Eq.~(\ref{eq:hall}).  With $\bm\Om_s=\Om_s\hat{\bm z}$,
\begin{equation}
v^{{\rm anom},a}_s=\frac{sg\mu_B}{2\hbar}\,\Om_s\,\varepsilon^{ab}\partial_bB,
\qquad
j_c^{a}=-e\sum_s\int f\,v^{{\rm anom},a}_s\frac{\ddk}{(2\pi)^{2}},
\end{equation}
so that
\begin{equation}
j_c^{a}=-\frac{eg\mu_B}{2\hbar}\,\varepsilon^{ab}\partial_bB\sum_s s\,\frac{C_s}{2\pi}
=-C^{\hyp}g\,\frac{e\mu_B}{h}\,\varepsilon^{ab}\partial_bB,
\label{eq:jc}
\end{equation}
where $\sum_ssC_s=2C^{\hyp}$ and $2\pi\hbar=h$.  The blocks add because $s$ and $C_s$ change sign together: the charge Hall response sums $\sum_sC_s$, which vanishes by Eq.~(\ref{eq:parity}), whereas the combination this current carries, $\sum_ssC_s$, does not.

Equation~(\ref{eq:jc}) has two complementary readings.  First, the two responses of the paper are dual.  An electric field shifts both blocks by the same potential $-e\bm E\cdot\bm r$: the charge current is then proportional to $\sum_sC_s$ and vanishes, while the moment current is proportional to $\sum_ssC_s=2C^{\hyp}$.  A field gradient shifts them by opposite potentials $\mp\tfrac12g\mu_BB$: the roles exchange, the charge current becomes proportional to $\sum_ssC_s$ and the moment current to $\sum_sC_s=0$.  The same integer therefore appears in whichever channel is not cancelled, which is why one and the same $C^{\hyp}$ governs Eq.~(\ref{eq:hall}) and Eq.~(\ref{eq:jc}).  Second, the coefficient follows from adiabatic pumping alone.  Threading one flux quantum~\cite{Thouless1982} pumps $C_s$ electrons of block $s$, hence a moment $g\mu_BC^{\hyp}$ across the sample, and the same adiabatic argument applied to a slowly varying $B(\bm r)$ reproduces Eq.~(\ref{eq:jc}); the two derivations share only the assumption that the gap does not close.

Two possible corrections are absent.  The wavepacket's own orbital moment does not enter: the orbital moment of a two-dimensional band points along $\hat{\bm z}$, whereas a field along $\nn_\parallel$ lies in the plane of the moments and is perpendicular to $\hat{\bm z}$, so $-\bm m_{\rm orb}\cdot\bm B$ vanishes and the force $-\nabla_{\bm r}[m_{\rm orb}(\kk)B(\bm r)]$ that it would produce is absent with it.  The weight $g$ is also not a free, $\kk$-dependent coefficient: the only entry that couples inside a block is $g^{yy}=2\cos(\theta/2)$, and $g_{L}^{yy}=0$, so the charge current of Eq.~(\ref{eq:jc}) carries the integer $C^{\hyp}$ multiplied by a single number fixed by the canting.

Because $j_c\propto\varepsilon^{ab}\partial_bB$ is divergence-free, the current closes on itself and cannot be drawn off at contacts.  Around a localized gradient it is a bound current: for a region of linear size $L$ the total current is of order $j_cL$ and the magnetic moment is of order $j_cL^{3}$, so the moment is not quantized.  The gradient response is the bulk counterpart of the quantized edge conductance, with its sign fixed by $C^{\hyp}$.  Where the gradient is uniform over a strip it is a persistent current along the strip, not a current between contacts.  It reverses with $\partial B$, vanishes outside the topological window, and is linear in $B$, which distinguishes it from the ordinary Lorentz response of the same geometry, quadratic in $B$ and present in the trivial phase as well.

\emph{Hyperspin chemical potential.}  The Zeeman term is $-\lambda\vJ_y$ with $\lambda=g\mu_BB/\hbar$.  Because $\vJ_y$ is conserved and generates a $\mathrm U(1)$, a field along $\nn_\parallel$ is not a perturbation but a chemical potential for the hyperspin, and a field varying in space is a hyperspin voltage.  A spin-orbit-coupled magnet cannot supply such a potential: there $\lambda$ relaxes through the same coupling that makes the spin nonconserved, and no equilibrium spin voltage exists.

The hyperspin density is not a fluid.  Since $j_y$ takes the single value $\pm\hbar/2$ on both bands of block $s$, the density is fixed by the occupations alone, $\langle J_y\rangle=(\hbar/2)(n_+-n_-)$, and with both blocks filled it vanishes.  The susceptibility therefore vanishes identically as long as $\mathrm U(1)$ hyperspin symmetry holds,
\begin{equation}
\chi_y\equiv\frac{\partial\langle J_y\rangle}{\partial B}=0,
\end{equation}
and becomes nonzero only through the inter-block coupling that breaks it: for $V(\kk)J_x$, $\chi_y\propto|V|^{2}/\Delta$.  A field changes $\langle J_y\rangle$ only where the gap closes, at the quenching field, so the hyperspin cannot be accumulated, only transferred from one block to the other.

\twocolumngrid
\end{document}